\pdfoutput=1
\documentclass[preprint,nopreprintline,12pt]{elsarticle}
\usepackage[T1]{fontenc}
\usepackage[utf8]{inputenc}
\usepackage{microtype}
\usepackage{booktabs,tabularx,array,amsmath,amssymb,graphicx,subcaption}
\usepackage[margin=25mm]{geometry}
\usepackage[section]{placeins}
\usepackage{xcolor}
\usepackage{xspace}
\usepackage[hidelinks]{hyperref}

\newcommand{\armSTRgm}{\textsf{STR-gm}\xspace}
\newcommand{\armMODQone}{\textsf{MODQ-1}\xspace}
\newcommand{\armMODQtuned}{\textsf{MODQ-tuned}\xspace}
\newcommand{\armMODQrule}{\textsf{MODQ-rule}\xspace}
\newcommand{\armONEraw}{\textsf{ONE-raw}\xspace}
\newcommand{\armONEtuned}{\textsf{ONE-tuned}\xspace}
\newcommand{\armBLKraw}{\textsf{BLK-raw}\xspace}
\newcommand{\armBLKtuned}{\textsf{BLK-tuned}\xspace}
\newcommand{\armBLKSraw}{\textsf{BLKS-raw}\xspace}
\newcommand{\armSSVM}{\textsf{SSVM}\xspace}
\newcommand{\armBLKmerge}{\textsf{BLK-merge-raw}\xspace}
\newcommand{\armBLKsplit}{\textsf{BLK-split-raw}\xspace}

\newcommand{\blockS}{\textsf{block-S}\xspace}
\newcommand{\blockG}{\textsf{block-G}\xspace}
\newcommand{\term}[1]{\texttt{#1}}

\newcommand{\vSupported}{\textsc{supported}\xspace}
\newcommand{\vKilled}{\textsc{killed}\xspace}
\newcommand{\vInconclusive}{\textsc{inconclusive}\xspace}

\newcommand{\Tset}{\mathcal{T}}

\newcommand{\smax}{s_{\max}}

\newcolumntype{Y}{>{\raggedright\arraybackslash}X}



\hypersetup{pdftitle={Recovering documented subsystem boundaries from flattened Simulink models: A benchmark of architectural granularity and resolution transfer},pdfauthor={Jinho Jeong, Young-Jin Yoo, Jin-Hoi Kim, Jongeun Choi}}

\begin{document}
\begin{frontmatter}
\title{Recovering documented subsystem boundaries from flattened Simulink models: A benchmark of architectural granularity and resolution transfer}

\author[aff1]{Jinho Jeong}
\author[aff2]{Young-Jin Yoo}
\author[aff2]{Jin-Hoi Kim}
\author[aff1]{Jongeun Choi\corref{cor}}
\cortext[cor]{Corresponding author.}
\ead{jongeunchoi@yonsei.ac.kr}
\address[aff1]{School of Mechanical Engineering, Yonsei University, Seoul 03722, Republic of Korea}
\address[aff2]{P\&P Advisory Co., Ltd., Seoul 04387, Republic of Korea}

\begin{abstract}
\noindent\textbf{Context:} Engineers who inherit or migrate a Simulink model may find its subsystem hierarchy flattened or missing. They must then judge, largely from the connections, which blocks belong together and how large the groups should be.

\noindent\textbf{Objectives:} We test how well automatic grouping recovers documented subsystems, whether a resolution tuned on small models carries over to larger ones, and what common metrics show or hide.

\noindent\textbf{Methods:} Under a privately time-stamped, pre-registered protocol, we trained on 130 public Simulink models with 15--60 connected blocks and compared twelve methods on 249 others. The main candidate was a learning rule, block moves, meant to find the group size without tuning. A separate prospective study tested a per-model resolution selector on 380 larger models. Exploratory analyses examined boundary errors, three agreement metrics (adjusted Rand index (ARI), MoJoFM, a2a) and three recovery algorithms (TurboMQ, ACDC, LIMBO).

\noindent\textbf{Results:} The planned primary corpus, six Modelica libraries, yielded too few usable models to be evaluated. On Simulink, block moves missed the registered success criteria, and modularity clustering had higher mean ARI (0.31 against 0.28). On larger models, the selector raised mean ARI by 0.032 (95\% interval 0.011 to 0.053) over the resolution tuned on small models; one coarser fixed resolution, chosen afterwards, recovered 0.031. With root-level blocks scored too, these gains were 0.018 and 0.008. Per model, the coarser setting split fewer subsystems (45.5\% against 56.1\%) but hid more links between subsystems (88.5\% against 83.4\%). ARI and a2a rewarded this change; MoJoFM penalised it. All three recovery algorithms scored below this setting.

\noindent\textbf{Conclusion:} Modularity clustering is an inexpensive baseline that block moves did not beat. No single metric separated the two kinds of boundary error; studies should report split subsystems, hidden links and the treatment of root-level blocks separately. Review effort was not measured.
\end{abstract}

\end{frontmatter}
\thispagestyle{empty}

\section{Introduction}\label{sec:intro}

A Simulink model documents its architecture through a hierarchy of subsystems. The hierarchy shows which blocks belong together and which signals cross from one part to another. This information can be missing. An engineer may inherit a flat legacy diagram, migrate a model between tools, or restructure one to follow modelling guidelines \cite{maab-db0144}, and then needs candidate subsystem boundaries \cite{madni2018,garmendia2019}. Once a diagram has been flattened, its subsystem containers, their names and the layout are gone, and what mainly remains is how the blocks are connected. Existing modularity metrics for Simulink assess a hierarchy that is already there; they do not reconstruct one \cite{dajsuren2013}.

Reconstructing the boundaries is a graph-clustering problem. Algorithms from software architecture recovery \cite{mitchell2006,garcia2013}, community detection \cite{newman2004} and design structure matrices \cite{browning2001,eppinger2012} all group tightly connected elements. A central difficulty is deciding how large the groups should be, because connectivity alone does not settle it. In modularity clustering, for example, a resolution parameter $\gamma$ controls the granularity: a low value gives a few large groups, a high value many small ones \cite{reichardt2006,fortunato2007resolution,lancichinetti2011}. Groups that are too small split subsystems. Groups that are too large hide the interfaces between them. Someone has to choose $\gamma$, by hand or with the help of documented examples.

We study two ways to learn this choice from documented models. The first learns the grouping itself. A score is fitted to every pair of blocks in models whose subsystems are known, and the partition with the highest total score is returned (Section~\ref{sec:method}). In three earlier studies \cite{prior-irl}, on proprietary industrial assemblies and on 56 public products of the Oregon State Design Repository (OSDR) \cite{bohm2008,ferrero2022classifying}, we fitted such scores by comparing each documented partition with alternatives that move one component at a time (\emph{one-move}). This showed no advantage over modularity, and on the OSDR products used for exploration it merged too much. One reason may be that single moves never test whether two whole modules should be merged. Alternatives that merge or split whole modules (\emph{block moves}) improved the untuned results on OSDR (Supplementary Section~S2.12), but all 56 products had been examined by then, so the idea needed a test on new data. The second way is simpler: a selector picks $\gamma$ for each diagram from its link graph, and the question is whether a selector trained on small models also works on larger ones.

Conclusions also depend on how a recovered partition is scored. Some blocks sit directly at the root of a model and belong to no subsystem. One rule scores each of them as a group of its own (\emph{R0}); another scores only the blocks inside subsystems (\emph{R1}). Metrics differ too. The adjusted Rand index (ARI) \cite{hubert1985} counts pairs of blocks that are grouped alike, whereas MoJoFM \cite{wen2004} and a2a \cite{le2015a2a}, both used in software architecture recovery, count the operations that turn one partition into the other. We report both rules and all three metrics, and ask three research questions:
\begin{description}
\item[RQ1 (learning the granularity):] On small models (15--60 connected blocks), do block moves recover the documented subsystem granularity without tuning, and does the answer depend on whether root-level blocks are scored?
\item[RQ2 (transfer to larger models):] On larger models (more than 60 connected blocks), does a resolution selector trained on small models improve recovery over one common resolution tuned on small models ($\gamma=0.50$), and how much of the gain does a single coarser resolution recover at lower cost?
\item[RQ3 (boundary errors and metrics):] How do coarser groups and three established algorithms (Bunch-style TurboMQ \cite{mitchell2006}, structural ACDC \cite{acdc2000} and LIMBO \cite{limbo2005}) trade split subsystems against hidden interfaces, and how do ARI, MoJoFM and a2a reflect this trade-off?
\end{description}

The answers rest on evidence of different strength, which we keep apart. RQ1 was tested under a protocol that was sealed before the data were downloaded, with 130 training and 249 held-out models. The selector of RQ2 was tested in a separate prospective study, designed after the RQ1 results were known: it trained on all 379 small models and sealed its predictions for 380 larger ones before scoring. All other analyses, including the coarser fixed resolution and RQ3, are exploratory and post hoc. The protocol named six Modelica libraries as the primary corpus and the SLNET collection of Simulink models \cite{slnet-zenodo,shrestha-slnet} as the replication corpus. Too few Modelica models passed an extraction check (gate G3), so that part stopped before any method was fitted. All performance results therefore concern SLNET, which remains a replication and was not pooled with other data.

The main findings are:
\begin{itemize}
\item \emph{Block moves were not confirmed as a solution to the granularity problem.} They missed the registered success criteria and, under R0, returned too few groups on most models. Modularity, even without tuning, had higher mean ARI. Whether root-level blocks were scored changed which learned method had the higher mean (Sections~\ref{sec:results}--\ref{sec:posthoc}).
\item \emph{A coarser resolution helped on average on larger models.} The selector improved mean ARI by 0.032 over $\gamma=0.50$. A fixed $\gamma=0.25$, chosen afterwards, recovered 0.031 of this with one clustering run instead of nine. When root-level blocks were scored as well, the gains were 0.018 and 0.008, so the selector kept an advantage there (Section~\ref{sec:size-transfer}).
\item \emph{No single metric separated the two kinds of boundary error.} Coarser groups split fewer subsystems but hid more interfaces; ARI and a2a rose while MoJoFM fell. TurboMQ, structural ACDC and LIMBO all agreed less with documented subsystems than fixed $\gamma=0.25$ (Section~\ref{sec:size-transfer}).
\end{itemize}

\section{Related work}\label{sec:related}

\subsection{Software architecture recovery, Simulink modularisation and evaluation}\label{sec:related-sar}
Software architecture recovery partitions dependency graphs into candidate subsystems and compares recovered groupings against documented decompositions \cite{mitchell2006,maqbool2007,garcia2013}. Classic algorithms make distinct granularity assumptions. Bunch \cite{mitchell2006} maximises Modularization Quality (TurboMQ), a sum over clusters that rewards cohesion against coupling and sets the module count from the graph alone. ACDC \cite{acdc2000} combines structural patterns on directed dependencies (subgraph dominators and orphan adoption) with source-code patterns based on file names and directories. LIMBO \cite{limbo2005} merges entities hierarchically by least information loss and chooses the cluster count $k$ by comparing successive clusterings. Later work develops graph-based \cite{pourasghar2021} and multi-layer clustering \cite{andreopoulos2007} and adds lexical or semantic information \cite{belle2016,yang2022}. A flattened Simulink diagram loses subsystem names, paths and layout, and we also withhold block names, so name-based patterns do not apply. We therefore evaluate three baselines that use only the topology: Bunch-style TurboMQ, and structural adaptations of ACDC (links and signal direction) and LIMBO (links).

Comparative work has found only partial agreement between structural clusterings and documented architectures \cite{garcia2013}, just as communities in networks need not coincide with node metadata \cite{yang2015,peel2017}. Agreement is measured in two ways. Pair-based metrics, such as ARI \cite{hubert1985} and pair F1, compare which pairs of entities are grouped together. Edit-based metrics count the operations that turn one partition into the other. MoJo \cite{tzerpos1999} counts Moves of single entities and Joins of whole clusters, and MoJoFM \cite{wen2004} rescales this distance to 0--100 against the worst possible partition for the reference. Reuniting two pieces of a split subsystem takes one Join, whereas separating a cluster that merges two subsystems takes one Move per misplaced entity. MoJoFM therefore tends to penalise groups that are too large more than groups that are too small. Architecture-to-architecture similarity (a2a) \cite{le2015a2a,behnamghader2017} matches the clusters of the two partitions and is symmetric. Its scores occupy a compressed scale when both partitions hold the same entities: one cluster against all singletons still scores about 60\%, and two random six-group partitions of 60 entities average 84\% (Supplementary Section~S14.1). Neither kind of metric measures human effort, which requires dedicated effort models \cite{tan2024rearrange}.

Simulink models are increasingly studied as software-engineering artefacts \cite{dajsuren2013,shrestha2023replicability,nejati2023}, and guidelines such as \texttt{db\_0144} \cite{maab-db0144} advise on their subsystems. Decomposition by information hiding has been applied to Simulink \cite{jaskolka2020}; it starts from design decisions, which a flattened diagram does not record. Public repositories are a growing source for architectural analyses \cite{soliman2025}; public Simulink corpora \cite{slnet-zenodo,shrestha-slnet} and open Modelica libraries \cite{fritzson2020} supply documented hierarchies at scale.

\subsection{Graph modularity, resolution limits and DSM clustering}\label{sec:related-modules}
Network modularity \cite{newman2004} is optimised greedily \cite{clauset2004}, by Louvain and Leiden \cite{blondel2008,traag2019}, or exactly via clique-partitioning integer programming \cite{grotschel1989,brandes2008}. Its resolution can be chosen from the data by fitting a planted-partition model \cite{newman2016}. Other methods set the granularity by minimising a description length: Infomap \cite{rosvall2008}, nested stochastic block models \cite{peixoto2014} and some clustering of design structure matrices (DSMs) \cite{yu2007}. Each graph studied here corresponds to a binary component DSM \cite{browning2001,eppinger2012}. We benchmark exact and greedy modularity, Leiden and, post hoc, Louvain and Infomap; stochastic block models were not tested.

\subsection{Learning partition objectives and pre-registered empirical evaluation}\label{sec:related-learning}
Inferring a partition score from documented decompositions mirrors inverse reinforcement learning \cite{ng2000irl}. Pair scores for correlation clustering \cite{bansal2004,finley2005} are typically trained with structural support vector machines (SVMs) \cite{tsochantaridis2005}, which search over all partitions. Besag's pseudo-likelihood \cite{besag1975} replaces a joint likelihood with the conditional probability of one variable at a time, and composite likelihoods \cite{lindsay1988,varin2011} generalise this to larger sets. Just as Gibbs samplers that update one variable at a time stall without split--merge proposals \cite{jain2004}, a fit based on single moves never compares a reference with the merger of two whole modules. Our block-move rule adds such comparisons (Section~\ref{sec:method-blk}).

Pre-registration separates exploration from confirmation \cite{nosek2018} and counters the inflated confirmation rates seen when teams replicate their own work \cite{shepperd2018}. Leakage \cite{kapoor2023} and duplicates shared between training and test data \cite{allamanis2019} are further risks. Sections~\ref{sec:refs} and~\ref{sec:prereg} describe our safeguards, including splits that keep duplicates together, sealed references and time-stamped freezes \cite{rfc3161}.

\section{Method}\label{sec:method}

Two points help in reading this section. One-move and block-move fits use the same score and the same solver; they differ only in the alternatives with which a documented partition is compared. A \emph{raw} method is used as fitted, and a \emph{tuned} method has its resolution adjusted on the exploration models. All definitions were fixed at the first freeze of the protocol (F0; Section~\ref{sec:prereg-stages}). The one-move fit and the solver come unchanged from our earlier studies \cite{prior-irl}, and the block-move rule from later exploration on OSDR (Supplementary Section~S2.12).

\subsection{Items, components and references}\label{sec:method-setting}
An item $p$ is one model. Its components $V_p$ are its $n_p$ linked leaves, that is, the blocks that remain after subsystems have been opened and that have at least one connection. The \term{link} graph $G_p=(V_p,E_p)$ is undirected and has $m_p$ edges. Each pair of leaves has features $\phi_{ij}\in\mathbb{R}^F$, computed from connection records and from equality of block type, never from names. A partition $P$ groups $V_p$ into $k(P)$ modules, singletons included, and $i\sim_P j$ means that $i$ and $j$ share a module. The reference $P^\star_p$ follows the top-level subsystems that the model's authors documented (Section~\ref{sec:refs}). Methods are fitted and tuned on the exploration (training) models, denoted $\Tset$, and tested on held-out models. References of test models were withheld until all predictions had been saved.

\subsection{Pair reward, partition score and exact decoding}\label{sec:method-decode}
Every pair of leaves receives a score, and a partition is scored by summing over the pairs it groups together:
\begin{equation}\label{eq:score}
s_{ij}=\theta^\top\phi_{ij}+b,\qquad S(P)=\sum_{\{i,j\}:\,i\sim_P j} s_{ij}.
\end{equation}
The weights $\theta$ rank pairs. The intercept $b$ is added to every pair, so it governs how much is grouped together. The score defines a probability $p(P)\propto\exp S(P)$, which we call the Gibbs model. The partition with the highest score solves a clique-partitioning problem \cite{grotschel1989}:
\begin{equation}\label{eq:decode}
\max_{x}\ \sum_{i<j} s_{ij}\,x_{ij}\quad\text{s.t.}\quad x_{ij}+x_{jk}-x_{ik}\le 1\ \text{for all distinct } i,j,k,\qquad x_{ij}\in\{0,1\}.
\end{equation}
We call solving~\eqref{eq:decode} \emph{decoding}. HiGHS \cite{huangfu2018} solves it to optimality, with a small deterministic perturbation to break ties and a limit of 1,800\,s. A run that reaches the limit returns its best solution so far and is marked as stopped (Supplementary Section~S9.1).

Raising $b$ with $\theta$ fixed never reduces the number of co-assigned pairs in the optimal partition, although the number of modules need not change monotonically (Supplementary Section~S5.4). Tuning uses this. A \emph{resolution offset} $c$ shifts the intercept to
\begin{equation}\label{eq:offset}
b_c=b-c\,\smax,\qquad \smax=\max\bigl(\{1\}\cup\{\theta^\top\phi_{ij}\}\bigr),
\end{equation}
where the maximum runs over pairs in the exploration models. Raw methods use $c=0$.

\subsection{One-component-move pseudo-likelihood}\label{sec:method-one}
Take a documented partition $P^\star$ and detach one leaf $i$. The leaf could rejoin its module, join another module or stand alone. These partitions form the choice set $\mathcal{C}_i(P^\star)$, and the documented choice has probability
\begin{equation}\label{eq:choice}
\pi(P^\star\mid\mathcal{C})=\frac{\exp S(P^\star)}{\sum_{Q\in\mathcal{C}}\exp S(Q)}.
\end{equation}
Fitting maximises the product of these probabilities over all leaves in $\Tset$, with a ridge penalty ($\lambda=1$) on $\theta$ and none on $b$, using L-BFGS-B followed by Newton steps. Such sets never compare $P^\star$ with the merger of two modules that each have several members. A partition can therefore beat every single move and still lose to a whole-module merge; Supplementary Section~S5.3 gives a four-component example. The earlier OSDR results showed the matching symptom: positive intercepts and raw partitions with too few modules \cite{prior-irl}. (In the industrial study the intercept was negative.)

\subsection{Block-move pseudo-likelihood}\label{sec:method-blk}
The block-move rule keeps all one-component sets and adds two families of sets for whole modules. (``Block'' here means a module, not a Simulink block.) Write $\Phi(A,B)=\sum_{i\in A,\,j\in B}\phi_{ij}$ and let $\mathcal{N}(i)$ be the leaves linked to $i$.
\begin{itemize}
\item \emph{Merge sets.} Each module $A\in P^\star$ forms a set that contains $P^\star$ and every merger of $A$ with another module $B$. A merger changes the score by
\begin{equation}\label{eq:merge}
S(P^\star_{A\cup B})-S(P^\star)=\theta^\top\Phi(A,B)+b\,|A|\,|B|.
\end{equation}
\item \emph{Split sets.} Each module $A$ with $|A|\ge 3$ forms a set that contains $P^\star$ and the distinct splits of $A$ into $S_i=\{i\}\cup(\mathcal{N}(i)\cap A)$ and $A\setminus S_i$, for $i\in A$ and $2\le|S_i|\le|A|-1$. A split changes the score by
\begin{equation}\label{eq:split}
S(P^\star_{S_i\mid A\setminus S_i})-S(P^\star)=-\bigl(\theta^\top\Phi(S_i,A\setminus S_i)+b\,|S_i|\,|A\setminus S_i|\bigr).
\end{equation}
\end{itemize}
Optimisation and penalty are as in Section~\ref{sec:method-one}. The added sets also change how much each model and the penalty weigh, so our comparisons concern complete fitting procedures.

The rule has a known theoretical weakness. A rule is \emph{closed} if every partition in a choice set would itself generate that same set. One-move sets are closed. Merge and split sets are built around the documented partition and are not. A closed rule yields a composite likelihood \cite{lindsay1988,varin2011}, whose estimates approach the true score as data accumulate, under standard conditions. The block-move fit has no such guarantee: in all 23 small synthetic designs that we enumerated (Supplementary Section~S8.4), its intercept settled below the true value, by 0.08 to 0.27. We therefore treat it as a practical surrogate.

\subsection{Closed rules, theoretical properties and comparators}\label{sec:method-closed}\label{sec:method-theory}\label{sec:method-features}\label{sec:method-arms}
To see whether closedness matters in practice, two closed rules were also fixed at F0. \blockS considers only merges and splits of two connected parts that are joined by at most three links ($\kappa=3$); its raw version is \armBLKSraw. \blockG was fitted but not decoded. Supplementary Section~S8 gives the theory, which was fixed before data access.

The pair features are whether two leaves are linked (\term{link}), linked by signals in both directions (\term{recip}), or unlinked but share a neighbour (\term{dsm2}); a modularity null term \term{kk} $=k_ik_j/2m$, where $k_i$ is the number of links of leaf $i$ and $m$ the number of links in the graph; and, for SLNET, the link type and equality of block type (\term{same\_type}; Supplementary Table~S2).

Table~\ref{tab:arms} lists the twelve registered methods, called arms. Modularity is a special case of~\eqref{eq:score}: exact modularity decodes $A_{ij}-\gamma\,k_ik_j/2m$ with~\eqref{eq:decode} \cite{newman2004,reichardt2006}, where $A_{ij}$ is 1 for linked pairs and 0 otherwise. Greedy modularity \cite{clauset2004} uses the NetworkX implementation \cite{hagberg2008}. Neither needs documented examples at $\gamma=1$. \armMODQrule adds a rule for singletons, which turned out to be empty, so it equals \armMODQtuned. \armSSVM is a structural SVM \cite{tsochantaridis2005} and is descriptive only (Supplementary Section~S9). Tuning selected $c$ (13 values for one-move, 11 for block moves) or $\gamma$ (nine values from 0.25 to 3.0) by mean ARI on the exploration models under R0.

\begin{table}[tbp]
\centering
\caption{Registered arms (methods) and study labels. Every learned or tuned arm uses the exploration models $\Tset$ only. Raw arms use $c=0$. H1--H5 and L are the contrasts of Section~\ref{sec:prereg-hyp}.}\label{tab:arms}
\footnotesize\setlength{\tabcolsep}{4pt}
\begin{tabularx}{\linewidth}{@{}>{\raggedright\arraybackslash}p{0.21\linewidth} Y >{\raggedright\arraybackslash}p{0.15\linewidth} >{\raggedright\arraybackslash}p{0.24\linewidth}@{}}
\toprule
Arm / label & Definition & Resolution & Role\\
\midrule
\armSTRgm, \armMODQone & greedy and exact modularity on \term{link} graph & $\gamma=1$ & descriptive baselines\\
\armMODQtuned, \armMODQrule & tuned exact modularity (with singleton rule) & $\gamma$ tuned & H3, L; \armMODQrule descriptive\\
\armONEraw, \armONEtuned & one-move pseudo-likelihood (raw / tuned) & $c=0$ / tuned & H1 / H2, L comparators\\
\armBLKraw, \armBLKtuned & block-move surrogate (raw / tuned) & $c=0$ / tuned & main candidate (H1--H5) / H4\\
\armBLKSraw & closed rule \blockS ($\kappa=3$, $\lambda=1$) & $c=0$ & secondary arm (H5)\\
\armSSVM, \armBLKmerge, \armBLKsplit & structural SVM; merge-only and split-only ablations & own $b$ / $c=0$ & descriptive comparators\\
\midrule
R0, R1 (R2--R4) & scoring rules: all linked leaves, or interiors only (other cuts of the hierarchy) & does not affect decoding & targets of the small and large studies (Section~\ref{sec:refs})\\
F0, F0.5, F1; G3 & freezes of protocol, parser and fitted settings; Modelica extraction gate & fixed in advance & Section~\ref{sec:prereg-stages}\\
\bottomrule
\end{tabularx}
\end{table}

\section{Corpora and documented groupings}\label{sec:corpora}

Each model supplies two things: a documented hierarchy, which gives the reference partition, and a graph of connections between leaves, which is what the methods see. The resolution selector for larger models used only the anonymous link graph.

\subsection{Modelica and Simulink representations}\label{sec:c1}\label{sec:c2}
The primary corpus drew on six attribution-licensed Modelica libraries: Modelica Standard Library, Buildings, AixLib, IDEAS, ThermofluidStream and OpenIPSL \cite{msl410,wetter2014,mueller2016,jorissen2018,thermofluidstream,baudette2018} (Supplementary Table~S1). Component instances whose class is declared in the model's own package were opened, all others stayed leaves, and OpenModelica~1.26.9 \cite{fritzson2020} supplied the connections. Gate G3 required connections in at least 15 development models.

The replication corpus was SLNET~v2.0, with 9,117 Simulink files from 2,837 GitHub and MATLAB Central projects \cite{slnet-zenodo,shrestha-slnet,shrestha2023replicability}. Files were parsed without executing any model (Supplementary Section~S1). User subsystems were opened, while library-linked blocks, model references and Stateflow charts stayed leaves. Signal lines were traced through subsystem ports. Routing blocks were removed and their inputs linked directly to their outputs, so a wide bus or multiplexer links all blocks before it to all blocks after it \cite{amorim2023bus}. Leaves that share a physical connection were linked. Unconnected leaves and subsystem control ports were dropped.

\subsection{References, eligibility and separation}\label{sec:refs}\label{sec:eligibility-burned}\label{sec:eligibility-sealing}
Five rules turn a documented hierarchy into a reference partition. R0, the primary rule for the small models, makes each top-level subsystem one group and each leaf at the root a group of its own. R1 scores only the leaves inside subsystems (the \emph{interior}); the methods still partition the whole graph. R1 is the primary rule for the larger models (Section~\ref{sec:size-transfer}). The other rules test sensitivity: R2 cuts the hierarchy one level deeper, R3 skips placeholder levels, and R4 uses the finest documented grouping (Supplementary Table~S3).

Parsers and features were developed only on reserved development models. To check that no feature leaks the reference, we flattened the hierarchy of these models, erased labels and layout, and expanded subsystem boundaries; every feature kept bit-identical values (Supplementary Section~S9.2). Data were split by \emph{unit}: a unit is one project, or several projects joined because they contain structurally identical models \cite{shervashidze2011}. About one third of the units went to exploration and two thirds to held-out evaluation, and one model was kept from each group of duplicates. A model was eligible if it parsed, had 15--60 linked leaves, was connected and had at least two reference groups with several members. For held-out models the eligibility check returned only pass or fail, so memberships stayed sealed until all predictions had been saved.

\section{Pre-registered evaluation}\label{sec:prereg}

\subsection{Freezes, audit and decision rules}\label{sec:prereg-stages}\label{sec:prereg-disclosure}\label{sec:prereg-hyp}
All 56 OSDR products had informed the block-move rule and the thresholds, and the gain of raw block moves there had already shrunk from 0.113 ARI in exploration to 0.075 on held-out products (Supplementary Section~S2.12). Modelica and SLNET therefore served as fresh test corpora. Three freezes, each bound by a private RFC~3161 timestamp, fixed the study in stages. F0 fixed the features, rules, estimators, contrasts and verdict wording before either corpus was downloaded. F0.5 fixed the SLNET parser and split. F1 fixed all fitted settings and the record of the Modelica stop before the first held-out prediction (Section~\ref{sec:results-freezes}, Supplementary Section~S2). An audit of the exploration references could have switched the primary rule from R0 to R3, and more than 2\% stopped runs could have lowered the size limit from 60 to 50 leaves. Neither happened.

Seven contrasts were registered under R0:
\begin{itemize}
\item \emph{H1}: raw block moves improve on raw one-move, both in ARI (\emph{H1-ARI}) and in module-count error (\emph{H1-count}).
\item \emph{H2}: raw block moves are at most 0.02 ARI worse than tuned one-move (non-inferiority).
\item \emph{H3} and \emph{L}: raw block moves (H3) and tuned one-move (L) improve on tuned exact modularity.
\item \emph{H4}: raw block moves are at most 0.02 ARI worse than tuned block moves (non-inferiority).
\item \emph{H5}: raw block moves improve on the closed rule \blockS.
\end{itemize}

Each contrast is a mean of paired differences over the held-out models. The module-count error is relative, $e_p=|\hat{k}_p-k_{\mathrm{ref},p}|/k_{\mathrm{ref},p}$, with singletons included. A superiority contrast is \vSupported if the mean difference is at least 0.05 (0.10 for count error), its lower 95\% bound is above zero and at least 60\% of the models improve. It is \vKilled if the mean is negative. A non-inferiority contrast is \vSupported if the lower 95\% bound is above $-0.02$ \cite{wellek2010}, and \vKilled if the mean is below $-0.02$. Every other outcome is \vInconclusive. Intervals are percentile bootstraps with 10,000 draws \cite{efron1993}. Decisions used the bootstrap over models; we also report one over units, because models from one project may resemble each other.

One further condition applies to every \vSupported verdict. The contrast must be \emph{solver-clean}: every fit and every decode it depends on must have reached a certified optimum. Stopped decodes kept their best solution, ruled out \vSupported and were dropped in a sensitivity analysis.

H1 as a whole required both of its parts. The study counted as a success if H1 was \vSupported and H2 was not \vKilled on the primary corpus. The same rule defined a successful replication, without pooling; the replication could not replace the primary corpus.

\subsection{Gain ledger and verification}\label{sec:prereg-ledger}
Differences between methods can be split into the part due to tuning and the part due to the fitting rule; the protocol calls this the gain ledger (Supplementary Section~S2). Separate verification code, which reused the frozen fitting, bootstrap and decision functions, recomputed every contrast and verdict, refitted the learned models and repeated a seeded random 10\% of the held-out decodes (Section~\ref{sec:independent-reproduction}).

\section{Results}\label{sec:results}
\subsection{Corpus outcome}\label{sec:results-attrition}\label{sec:results-audit}
\begin{figure}[htbp]
\centering
\includegraphics[width=\linewidth]{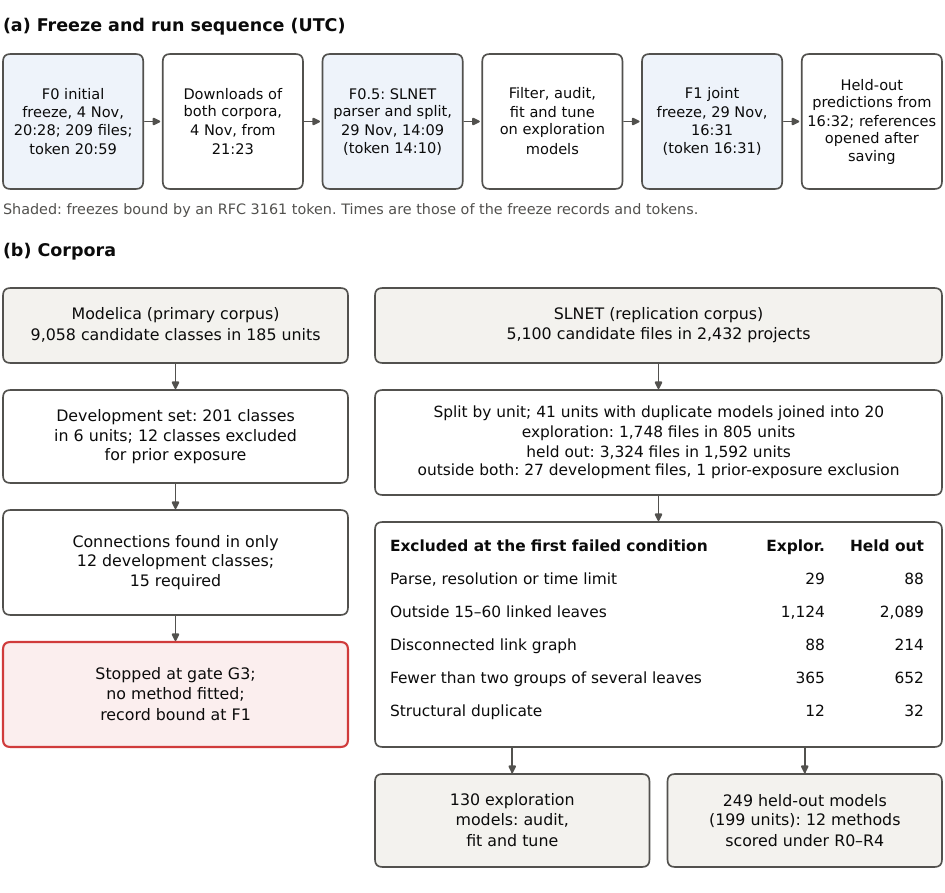}
\caption{Study flow. (a) Freezes and run phases with UTC dates and times (Supplementary Table~S12). (b) Modelica stopped at gate G3; SLNET exclusions are counted at the first failed R0 eligibility condition.}\label{fig:flow}
\end{figure}

The primary corpus stopped before any method was fitted (Figure~\ref{fig:flow}). Of 201 Modelica development classes, only 12 yielded connections between leaves, below the required 15, and the first author closed the primary study at gate G3 (Section~\ref{sec:discussion-gates}; Supplementary Table~S20). The protocol fixed the wording for this case in advance:
\begin{quote}
The pre-registered confirmation on the Modelica confirmation corpus was not run: the item records could not be built as frozen (no extraction route yielded connection sets on at least 15 burned items). No method was fitted or decoded on the Modelica confirmation corpus. No block-move result on the Modelica confirmation corpus is confirmatory.
\end{quote}
(``Burned'' items are the development models.)

Of 5,100 candidate SLNET files in 2,432 projects, 130 qualified as exploration models and 249 as held-out models. Most of the others had too few or too many leaves (Figure~\ref{fig:flow}b). In the exploration references, 30.0\% of the leaves sat at the root and 17.7\% of the groups with several members were not connected internally. Both shares were below the limits at which the primary rule would have changed, so R0 stayed in force (Supplementary Table~S13).

\subsection{Registered outcomes}\label{sec:results-decisions}
\begin{figure}[htbp]
\centering
\includegraphics[width=\linewidth]{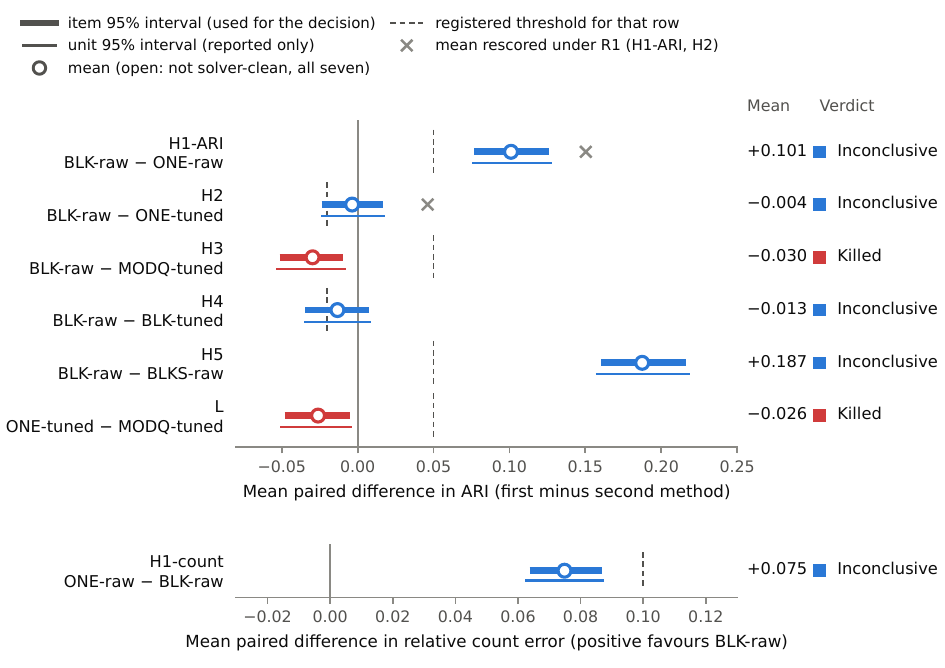}
\caption{Registered SLNET contrasts under R0 ($n=249$, 199 units). Thick bars: 95\% bootstrap intervals over models (used for decisions); thin bars: over units. Open markers: not solver-clean. Dashed lines: thresholds. Crosses: the same contrast under R1.}\label{fig:forest}
\end{figure}

\emph{The replication did not meet its success criteria.} Raw block moves beat raw one-move by the registered margin in ARI but not in module count, and they trailed tuned exact modularity (Figure~\ref{fig:forest}, Table~\ref{tab:heldout-contrasts}). All predictions for the 249 held-out models had been saved before the references were opened.

\begin{table}[htbp]
\centering
\caption{Registered SLNET contrasts on 249 held-out models from 199 split units (reference R0).}\label{tab:heldout-contrasts}
\small
\setlength{\tabcolsep}{2.2pt}
\begin{tabular*}{\linewidth}{@{\extracolsep{\fill}}lrrrrcl@{}}
\toprule
Contrast & Mean $\Delta$ & Item 95\% CI & Unit 95\% CI & W/T/L & Clean & Verdict\\
\midrule
\shortstack[l]{H1-ARI\\{\scriptsize BLK-raw\,\ensuremath{-}\,ONE-raw}} & $0.101$ & $[0.077,\,0.126]$ & $[0.076,\,0.128]$ & 155/58/36 & No & Inconclusive\\[2pt]
\shortstack[l]{H1-count\\{\scriptsize ONE-raw\,\ensuremath{-}\,BLK-raw}} & $0.075$ & $[0.064,\,0.087]$ & $[0.062,\,0.088]$ & 157/92/0 & No & Inconclusive\\[2pt]
\shortstack[l]{H2\\{\scriptsize BLK-raw\,\ensuremath{-}\,ONE-tuned}} & $-0.004$ & $[-0.024,\,0.017]$ & $[-0.024,\,0.018]$ & 87/29/133 & No & Inconclusive\\[2pt]
\shortstack[l]{H3\\{\scriptsize BLK-raw\,\ensuremath{-}\,MODQ-tuned}} & $-0.030$ & $[-0.051,\,-0.009]$ & $[-0.054,\,-0.008]$ & 78/54/117 & No & Killed\\[2pt]
\shortstack[l]{H4\\{\scriptsize BLK-raw\,\ensuremath{-}\,BLK-tuned}} & $-0.013$ & $[-0.034,\,0.008]$ & $[-0.035,\,0.009]$ & 85/23/141 & No & Inconclusive\\[2pt]
\shortstack[l]{H5\\{\scriptsize BLK-raw\,\ensuremath{-}\,BLKS-raw}} & $0.187$ & $[0.161,\,0.216]$ & $[0.157,\,0.219]$ & 200/27/22 & No & Inconclusive\\[2pt]
\shortstack[l]{L\\{\scriptsize ONE-tuned\,\ensuremath{-}\,MODQ-tuned}} & $-0.026$ & $[-0.048,\,-0.005]$ & $[-0.051,\,-0.004]$ & 118/22/109 & No & Killed\\[2pt]
\bottomrule
\end{tabular*}
\par\smallskip
\begin{minipage}{\linewidth}\footnotesize\raggedright Each row subtracts the second method from the first; Section~\ref{sec:prereg-hyp} gives the decision rules. Clean: every fit the comparison needs converged and every training-grid and held-out decode it needs was optimal or trivial; a comparison that is not clean cannot be \vSupported. H1-count uses relative count error $e=|\hat k-k_{\mathrm{ref}}|/k_{\mathrm{ref}}$ including singleton modules; a positive difference means BLK-raw has lower count error. All other rows use ARI. W/T/L counts positive, zero and negative paired differences. The unit bootstrap resamples split units and does not enter the decision.\end{minipage}
\end{table}

Against raw one-move (H1), block moves raised mean ARI by 0.101 and won on 155 of 249 models. They also reduced the module-count error by 0.075, but the whole interval ($[0.064,0.087]$) lay below the threshold of 0.10. Against tuned one-move (H2), the mean difference was $-0.004$ and the interval reached below $-0.02$, so non-inferiority was not shown. Paired differences varied 4.5 times as much as on OSDR; with this spread and no true difference, about 520 models would have been needed for 80\% power (Supplementary Section~S7.5). Tuned exact modularity had higher mean ARI than raw block moves (H3) and than tuned one-move (L). Both intervals exclude zero, and both contrasts received the registered label \vKilled.

Independently of these scores, no contrast was solver-clean. Eight of 2,739 exact held-out decodes and three training runs reached the 1,800\,s limit, which ruled out \vSupported everywhere. Without the stopped held-out models, H1-ARI and H5 would have been \vSupported, while H1-count and H2 would have stayed \vInconclusive (Supplementary Table~S17). The replication thus failed on two grounds, the count threshold and solver-cleanness.

\subsection{Granularity and reference sensitivity}\label{sec:results-sensitivity}
\emph{Modularity without tuning had higher mean ARI than every learned score.} Under R0, exact modularity at $\gamma=1$ (0.313) and greedy modularity (0.310) had the highest means of the twelve methods, and they stayed ahead of the learned scores under all four distinct rules, though by only 0.01 under R1 (Table~\ref{tab:twelve-methods}; R3 coincides with R0 here). The effect of tuning $\gamma$ to 0.5 was not distinguished from zero under R0 or R1. For one-move, by contrast, tuning was worth 0.105 ARI, and raw block moves recovered nearly all of that gain without tuning.

\begin{table}[htbp]
\centering
\caption{Mean ARI of all twelve methods on the 249 held-out SLNET models under the five reference rules, and mean number of predicted modules $\hat k$ under R0 (the R0 reference has 14.48 on average).}\label{tab:twelve-methods}
\small
\setlength{\tabcolsep}{3pt}
\begin{tabular*}{\linewidth}{@{\extracolsep{\fill}}llrrrrrr@{}}
\toprule
Method & Exploration references & $\hat k$ & R0 & R1 & R2 & R3 & R4\\
\midrule
\multicolumn{8}{@{}l}{\emph{Modularity}}\\
\quad \textsf{STR-gm} & none (greedy) & 5.14 & 0.310 & 0.481 & 0.307 & 0.310 & 0.328\\
\quad \textsf{MODQ-1} & none (exact, $\gamma=1$) & 5.16 & \textbf{0.313} & 0.480 & \textbf{0.315} & \textbf{0.313} & \textbf{0.333}\\
\quad \textsf{MODQ-tuned}$^{a}$ & tune $\gamma$ & 3.43 & 0.308 & \textbf{0.506} & 0.283 & 0.308 & 0.303\\
\quad \textsf{MODQ-rule} & tune $\gamma$ with rule & 3.43 & 0.308 & \textbf{0.506} & 0.283 & 0.308 & 0.303\\
\addlinespace[2pt]
\multicolumn{8}{@{}l}{\emph{One-component moves}}\\
\quad \textsf{ONE-raw}$^{a}$ & fit & 2.02 & 0.178 & 0.313 & 0.153 & 0.178 & 0.160\\
\quad \textsf{ONE-tuned}$^{a}$ & fit, tune offset & 4.41 & 0.282 & 0.418 & 0.277 & 0.282 & 0.290\\
\addlinespace[2pt]
\multicolumn{8}{@{}l}{\emph{Block moves}}\\
\quad \textsf{BLK-raw}$^{a}$ & fit & 2.79 & 0.279 & 0.464 & 0.247 & 0.279 & 0.257\\
\quad \textsf{BLK-tuned}$^{a}$ & fit, tune offset & 4.72 & 0.292 & 0.455 & 0.293 & 0.292 & 0.303\\
\quad \textsf{BLKS-raw}$^{a}$ & fit (closed rule) & 1.50 & 0.091 & 0.176 & 0.075 & 0.091 & 0.078\\
\quad \textsf{BLK-merge-raw} & fit (merge sets only) & 3.40 & 0.296 & 0.471 & 0.276 & 0.296 & 0.287\\
\quad \textsf{BLK-split-raw} & fit (split sets only) & 1.66 & 0.117 & 0.208 & 0.098 & 0.117 & 0.101\\
\addlinespace[2pt]
\multicolumn{8}{@{}l}{\emph{Large margin}}\\
\quad \textsf{SSVM}$^{b}$ & fit (uncertified) & 20.12 & 0.157 & 0.166 & 0.173 & 0.157 & 0.183\\
\bottomrule
\end{tabular*}
\par\smallskip
\begin{minipage}{\linewidth}\footnotesize\raggedright Comparisons outside the seven contrasts of Table~\ref{tab:heldout-contrasts} are descriptive and not adjusted for multiplicity. R1--R4 rescore the same saved partitions, and R3 coincides with R0 on every eligible model. The second column states how each method used the 130 exploration references. Bold: highest mean in a column. $^{a}$Arm of a registered contrast. $^{b}$Descriptive only; the fit was not certified.\end{minipage}
\end{table}

\begin{figure}[htbp]
\centering
\includegraphics[width=\linewidth]{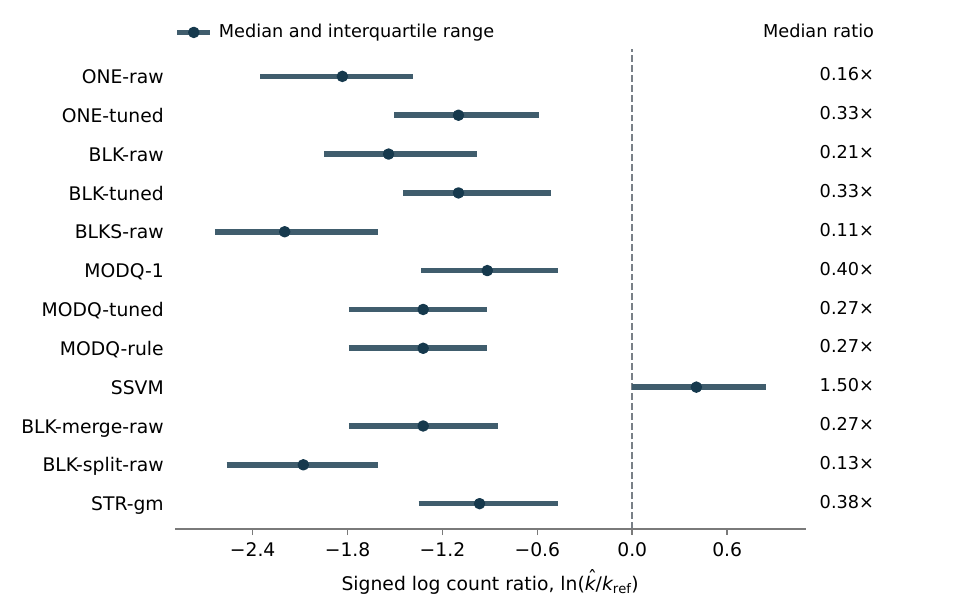}
\caption{Module counts across the 249 held-out SLNET models under R0: median and interquartile range of $\log(\hat{k}/k_{\mathrm{ref}})$ (right column: back-transformed ratio).}\label{fig:granularity}
\end{figure}

\emph{Block moves still returned too few groups.} Under R0 the documented partitions averaged 14.48 groups: 11.0 single leaves at the root, 3.3 subsystems with several leaves and 0.2 with one leaf. Raw block moves returned 2.79 modules on average, compared with 2.02 for raw and 4.41 for tuned one-move, and too few on 242 of 249 models (Figure~\ref{fig:granularity}). When only modules with several members were counted, their advantage over raw one-move in count error shrank to 0.024 and its interval included zero.

\emph{The treatment of root-level leaves changed which learned method had the higher mean.} When R1 left these leaves out of the scoring, the difference between raw block moves and tuned one-move moved from $-0.004$, not distinguished from zero, to $+0.046$. Under R2 and R4, which score them, tuned one-move stayed ahead. Tuned modularity stayed ahead of raw block moves under every rule. Agreement was also higher overall under R1: for raw block moves and modularity, 7.5--9.2 of 24.6 scored leaves per model would have to change group to match the reference, compared with 17.9--18.6 of 35.7 under R0 (Supplementary Section~S4.9, Table~S14). R1 is only a way of scoring: the methods still place root-level leaves in modules.

\subsection{Fits, freezes and verification}\label{sec:results-fits}\label{sec:results-freezes}\label{sec:independent-reproduction}\label{sec:results-heldout}
All six convex estimators converged on the exploration models. Tuning selected $c=0.05$ for one-move, $c=0.03$ for block moves and $\gamma=0.5$ for modularity. Of seven descriptive predictions registered in advance, three held, three failed and one did not apply (Supplementary Table~S16). One failure bears on the main question: block moves were expected to turn the intercept negative, but it stayed positive ($+0.0275$).

The timestamps place all three freezes before the first held-out decode (Figure~\ref{fig:flow}a, Supplementary Table~S12). All 2,988 held-out decodes returned a partition without reading a held-out reference. The verification code recomputed every contrast, refitted all seven learned models and repeated 300 decodes (25 models $\times$ 12 methods) without a mismatch (Supplementary Section~S4.10).

\section{Exploratory post hoc analyses of small-model boundaries}\label{sec:posthoc}
The R0 and R1 scores were known before we designed the analyses below. All are therefore exploratory and post hoc, and they alter no registered verdict. All but the worked example use the 249 held-out models.
\subsection{Why the ranking changes when root-level leaves are not scored}\label{sec:root-control}
R1 scores fewer leaves than R0, so the change in ranking could simply reflect smaller samples. To test this, we removed the same number of randomly chosen leaves from each model instead (4,096 draws; Supplementary Section~S5.1). The difference between raw block moves and tuned one-move then hardly moved (by $+0.0004$), whereas leaving out the root-level leaves moves it by $+0.050$. The excess of 0.049 has a 95\% unit interval of $[0.028,0.071]$. The change thus comes from the root-level leaves rather than from the smaller number of leaves. Single leaves, most of them at the root, also account for 95.7\% of the gap between the number of documented groups and the number returned by raw block moves.

\subsection{Tuning the comparators on R1}\label{sec:r1-retuning}
One-move had been tuned for R0, which could explain its weaker score under R1. We therefore tuned it again on the exploration models, this time for R1 (Supplementary Section~S12, Table~S31). This did not help: its R1 ARI on the held-out models was 0.418 before and 0.417 after. Raw block moves kept their lead of 0.047 ($[0.016,0.080]$). Tuned exact modularity stayed ahead of both learned methods, by 0.042 or more even when they were tuned for R1.

\subsection{Standard clustering methods and an upper bound}\label{sec:unsup-posthoc}
Other standard clustering methods did about as well as exact modularity under R0: Louvain (0.315), Leiden (0.313) and Infomap (0.306) all came within 0.007 ARI of it. Under R1, Infomap trailed it by 0.025 (Supplementary Section~S7). Choosing the resolution separately for each model could in principle help much more: with the best $\gamma$ for each model, picked by looking at its reference, mean ARI would rise to 0.446. This bound cannot be used as a method, but it motivated the selector of Section~\ref{sec:size-transfer}.

\subsection{Edit-based metrics and TurboMQ on small models}
Edit-based metrics can reverse a comparison. Under R1, raw block moves beat tuned one-move on ARI ($+0.046$) and a2a ($+1.28$ points, unit interval $[0.62,1.95]$) but trailed on MoJoFM ($-2.45$ points, $[-4.42,-0.49]$). The same split appears within modularity: $\gamma=1$ had the highest MoJoFM (78.1\%), and the coarser $\gamma=0.5$ the highest ARI, pair F1 and a2a (Supplementary Section~S14).

Bunch-style TurboMQ broke the small models into 14.38 clusters on average and trailed modularity on R0 ARI (0.179) and on every R1 metric. Its a2a under R0 was nevertheless higher (84.2\%) than that of every modularity and block-move method, probably because many small clusters resemble the many single leaves in the R0 reference. An edit-based score alone can therefore hide severe over-segmentation.

\subsection{A worked example}\label{sec:worked-case}
Supplementary Section~S5.2 traces one 15-leaf exploration model, selected by a rule that used no prediction or score. Raw block moves kept three related sink blocks together but merged them with another subsystem and three root-level leaves, returning two groups where R0 has nine.

\section{Resolution selection on larger Simulink models}\label{sec:size-transfer}
\newcommand{\sizeTransferMainResult}{Of 1,012 candidates, 475 received sealed predictions, and 380 of them, in 327 units, had a usable reference. Mean ARI was 0.418 with the selector and 0.385 at the common resolution. The difference was $+0.032$ (95\% unit interval $[0.011,0.053]$), which met the criterion set in advance.}
\newcommand{\sizeTransferSupplementResults}{%
Screening removed 221 models linked to previous exposure, 287 disconnected graphs and 29 duplicates, in that order. All graphs fell within the edge cap. All 475 retained graphs (409 joined units) received a partition from every policy. After unsealing, 12 had no multi-leaf subsystem and 83 had just one. Eligible models ranged from 61 to 7,413 linked leaves (median 121.5). The eligible 380 models contributed 73,462 interior leaves among 82,217 linked leaves. Four previously designated development or excluded files contained an unsupported variant. Their source bytes, units and projects were checked. The other 24 designated files also received a structural size check, including five large graphs.
\par
\begin{table}[htbp]\centering\small\caption{Prospective agreement with documented subsystem interiors on the larger models. All policies use the same eligible models. Paired contrasts use model weighting and joined-unit percentile intervals.}\label{tab:s-size-out}\begin{tabular}{lrr}\toprule Resolution policy & Mean ARI & Mean pair F1 \\ \midrule
Model-specific & 0.418 & 0.601 \\
Small-trained common ($\gamma=0.5$) & 0.385 & 0.552 \\
Default ($\gamma=1$) & 0.341 & 0.478 \\
\midrule Paired ARI contrast & Mean difference & 95\% interval \\ \midrule
Model-specific minus common & $+0.032$ & $[+0.011, +0.053]$ \\
Model-specific minus default & $+0.077$ & $[+0.049, +0.103]$ \\
Common minus default & $+0.045$ & $[+0.028, +0.061]$ \\
\bottomrule\end{tabular}\end{table}
\par
Against the common setting, the selector won on 186 models, tied on 56 and lost on 138. Giving each joined unit equal weight gave a mean difference of $+0.027$. Mean differences by linked-leaf count were 61--120 leaves ($+0.026$, 186 models), 121--240 leaves ($+0.022$, 126 models), 241+ leaves ($+0.066$, 68 models).
\par
Selector choices are listed as resolution (number of models), in grid order. Across all predictions they were 0.25 (416), 0.5 (12), 0.75 (12), 1 (0), 1.25 (26), 1.5 (1), 2 (4), 2.5 (4), 3 (0). Among eligible models they were 0.25 (336), 0.5 (6), 0.75 (10), 1 (0), 1.25 (24), 1.5 (1), 2 (1), 2.5 (2), 3 (0).
\par
The nine-resolution predictions for 475 models took 71.1 seconds with 1 worker. The blind rerun took 71.0 seconds. The longest first-pass item took 6.29 seconds. All predictions completed. A second scoring program used the same SLNET parser and graph construction, reconstructed R1 membership from the parser's parent records, and reproduced the scores and intervals using separate pair-count and bootstrap calculations. The production and prediction manifests each received a verified RFC~3161 timestamp before reference scoring.}

Scores here refer to R1 unless stated otherwise. Only the comparison of the selector with $\gamma=0.50$ and $1.00$ was specified in advance; everything after Section~\ref{sec:transfer-main} is exploratory.

\subsection{Prospective test of the selector}\label{sec:transfer-main}
The selector is a ridge regression that reads features of the anonymous link graph and picks one of nine resolutions. Partitions were computed with Leiden \cite{traag2019,reichardt2006}, which scales to large graphs. On the 249 small held-out models, already examined at that point, its mean ARI was 0.019 above that of the common resolution $\gamma=0.50$, with an interval that includes zero (Figure~\ref{fig:size-transfer}A). We then fitted the selector and the common resolution on all 379 small models, applied both to untouched models with more than 60 linked leaves from other units, and sealed all predictions before opening the references. Two earlier pilots aimed at R0 had missed their threshold for going on; we chose R1 as the target of this test after seeing the small-model R1 results (Supplementary Section~S11.1).

\emph{The selector beat the small-trained resolution on average.} \sizeTransferMainResult{} The gain was uneven: the selector won on 186 models, tied on 56 and lost on 138, and the median difference was 0.

\subsection{One coarser resolution instead of a selector}\label{sec:transfer-fixed}
\begin{figure}[tbp]
\centering
\includegraphics[width=\linewidth]{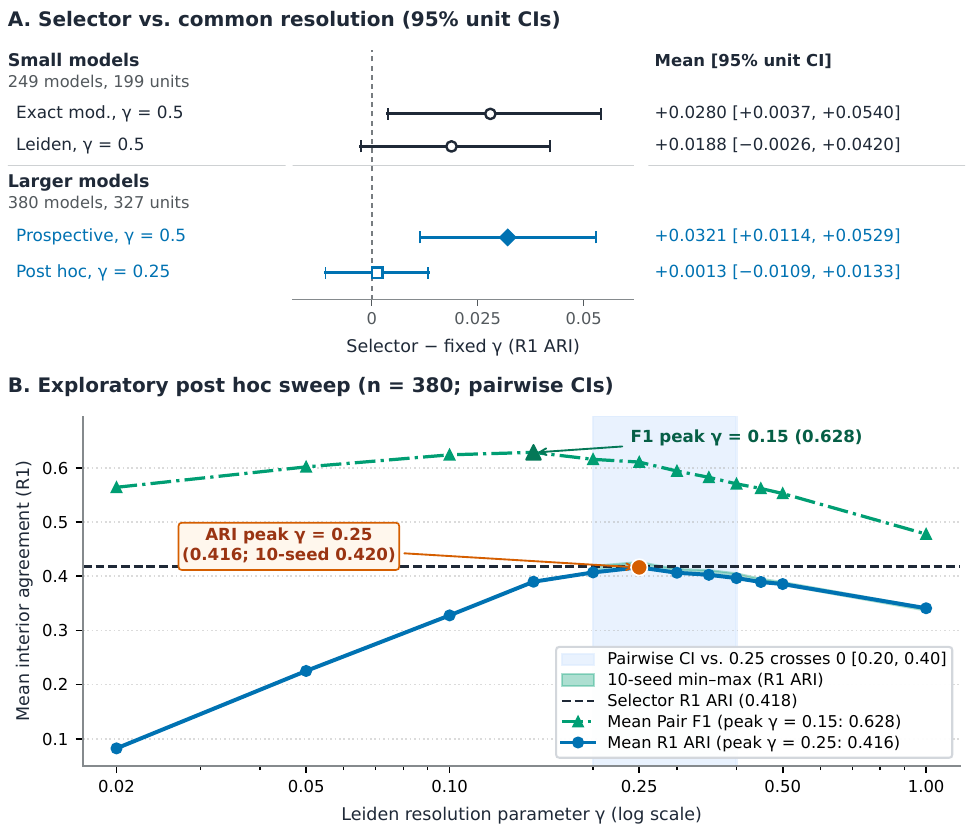}
\caption{Resolution on small and larger models. (A) Gain in R1 ARI of the selector over a fixed resolution (95\% unit intervals); the small models had already been examined. (B) Post hoc sweep over 12 resolutions on the 380 larger models: mean R1 ARI (band: 10 seeds), pair F1 and the selector (dashed). Shading: resolutions whose paired interval against $\gamma=0.25$ includes zero.}\label{fig:size-transfer}
\end{figure}

\emph{Under R1, a single coarser resolution recovered almost the whole gain.} The selector chose its coarsest option, $\gamma=0.25$, on 336 of the 380 models. We therefore added a fixed $\gamma=0.25$ after seeing the results. It reached 0.416, compared with 0.418 for the selector (difference 0.001, unit interval $[-0.011,0.013]$), with one Leiden run per model instead of nine (Table~\ref{tab:large-policies}). An interval that includes zero does not prove the two equal, and one corpus does not make 0.25 a universal default. In a sweep of 12 values, mean ARI peaked at 0.25, and values from 0.20 to 0.40 were not distinguished from it (Figure~\ref{fig:size-transfer}B, Supplementary Section~S11.5).

\begin{table}[tbp]
\centering
\caption{Nine methods on 380 larger models (327 units).}\label{tab:large-policies}
\scriptsize
\setlength{\tabcolsep}{3.0pt}
\begin{tabularx}{\linewidth}{@{}lrrrrrrrY@{}}
\toprule
Method & R0 ARI & R1 ARI & Pair F1 & MoJoFM & a2a & $\hat{k}_{\mathrm{int}}$ & Runs / Time & R1 status\\
\midrule
Default ($\gamma=1.00$) & 0.297 & 0.341 & 0.478 & \textbf{81.7\%} & 86.8\% & 9.95 & 1 / 7.0\,s & Pre-specified descr.\\
Small-trained ($\gamma=0.50$) & 0.323 & 0.385 & 0.552 & 79.2\% & 88.7\% & 6.66 & 1 / 5.9\,s & Prospective baseline\\
Model-specific selector & \textbf{0.341} & \textbf{0.418} & 0.601 & 75.7\% & 89.7\% & 5.25 & 9 / 70.7\,s & Prospective primary\\
Fixed coarse ($\gamma=0.25$) & 0.332 & 0.416 & \textbf{0.610} & 74.5\% & \textbf{89.9\%} & 4.76 & 1 / 6.1\,s & Exploratory post hoc\\
\midrule
Bunch TurboMQ (5 starts) & 0.085 & 0.089 & 0.125 & 56.9\% & 73.6\% & 78.73 & 5 / 13.5\,s & Exploratory post hoc\\
ACDC-uses & 0.140 & 0.171 & 0.272 & 69.2\% & 79.8\% & 47.56 & 20 / -- & Exploratory post hoc\\
ACDC-flow & 0.156 & 0.170 & 0.285 & 68.2\% & 80.4\% & 36.73 & 20 / -- & Exploratory post hoc\\
LIMBO-auto & 0.123 & 0.166 & 0.493 & 56.8\% & 87.0\% & 2.56 & 20 / -- & Exploratory post hoc\\
LIMBO-matched & 0.178 & 0.225 & 0.460 & 64.1\% & 86.7\% & 4.75 & 20 / -- & Exploratory post hoc\\
\bottomrule
\end{tabularx}
\par\smallskip
\begin{minipage}{\linewidth}\footnotesize\raggedright Pair F1, MoJoFM and a2a are scored under R1. $\hat{k}_{\mathrm{int}}$: predicted clusters with interior leaves (6.31 documented). Times are totals on one worker over 475 graphs (TurboMQ: CPU time over 380). ACDC and LIMBO: means over 20 random leaf orders, not timed separately. The status refers to R1 ARI; all other columns are exploratory. Bold: highest value in a column.\end{minipage}
\end{table}

\emph{Documented subsystems grow in size more than in number,} which may be why larger models favour a coarser resolution. From the small models to those with more than 240 leaves, the mean number of leaves rose 18.5-fold (from 36 to 660; the band's median is 380) but the mean number of top-level subsystems only 2.5-fold, from 3.47 to 8.84. In that largest band, $\gamma=1.00$ returned 19.38 clusters and $\gamma=0.25$ returned 9.19. Over all larger models, however, $\gamma=0.25$ returned too few (4.76 against 6.31 documented).

\subsection{Two illustrative cases}\label{sec:transfer-cases}
\begin{figure}[tbp]
\centering
\includegraphics[width=\linewidth]{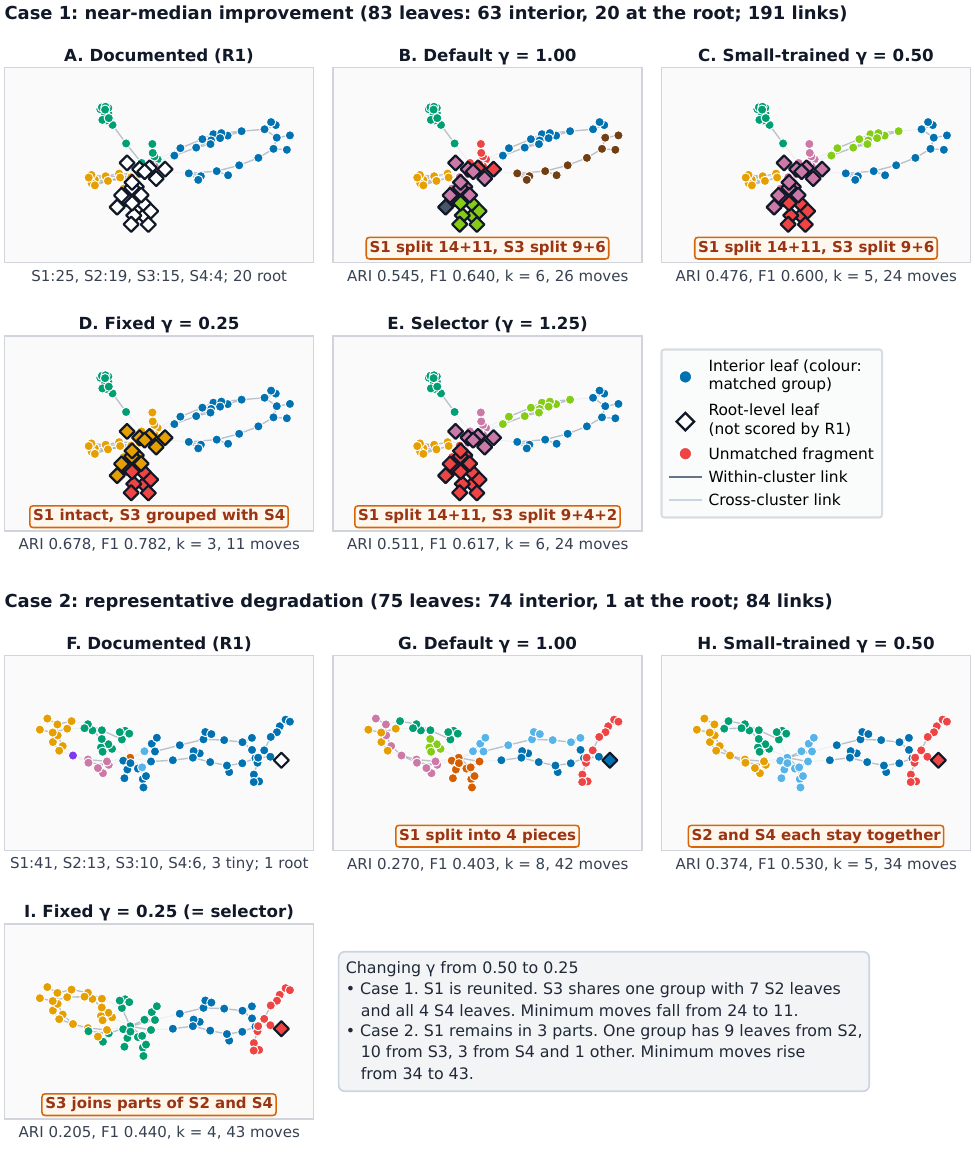}
\caption{Two anonymised larger models (exploratory). Node positions are fixed; colours match clusters to documented subsystems (circles), and diamonds mark root-level leaves. $k$: clusters with interior leaves; moves: leaves that would have to change group. In Case~1, $\gamma=0.25$ recovers S1 intact. In Case~2, it merges S3 with parts of S2 and S4 and leaves S1 split.}\label{fig:large-cases}
\end{figure}

Figure~\ref{fig:large-cases} shows one model that gained from the coarser resolution and one that lost, both selected by a rule written before any diagram was inspected (Supplementary Section~S11.6). In Case~1, $\gamma=0.25$ recovered the largest subsystem (S1), which every other setting had split, and ARI rose from 0.476 to 0.678. In Case~2, the same change left S1 split and merged one other subsystem with parts of two more, and ARI fell from 0.374 to 0.205.

\subsection{Boundary errors and metrics}\label{sec:boundary-errors}
\begin{figure}[tbp]
\centering
\includegraphics[width=\linewidth]{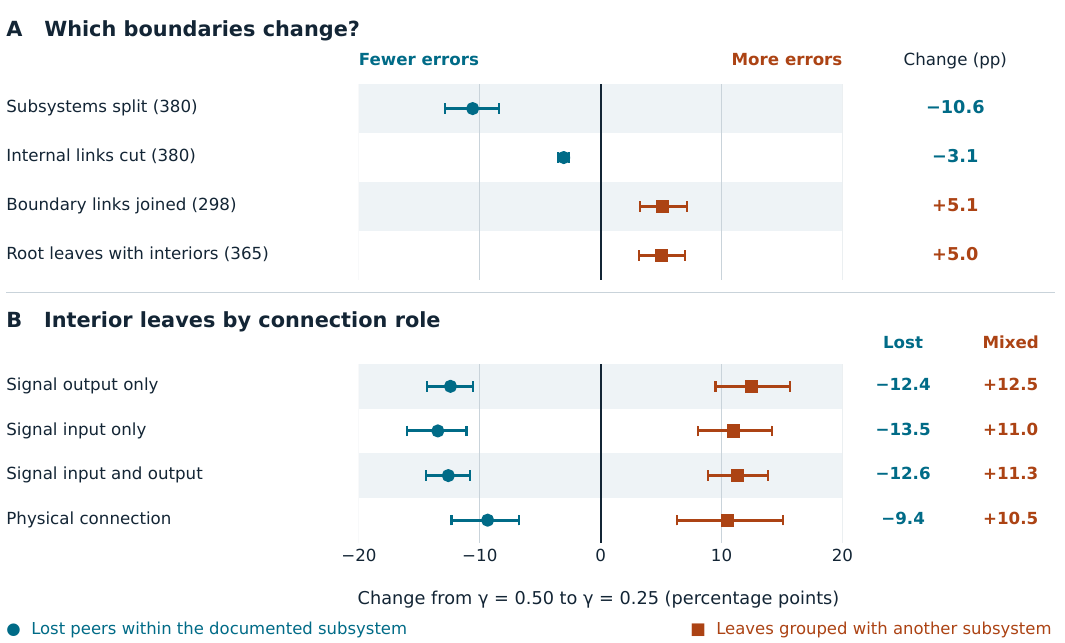}
\caption{Boundary errors when coarsening from $\gamma=0.50$ to $0.25$ (exploratory post hoc; 95\% unit intervals; Supplementary Tables~S33--S35). (A) Model-level rates with contributing diagram counts in parentheses. (B) Leaf-level peer separation (circles) and cross-subsystem mixing (squares) by connection role.}\label{fig:boundary-errors}
\end{figure}

\emph{Coarser groups traded one kind of boundary error for another.} Moving from $\gamma=0.50$ to $0.25$ cut the share of split subsystems from 56.1\% to 45.5\%, averaged over models and counting subsystems with several leaves. At the same time, the share of links between subsystems whose two ends fell into one group, and which were therefore hidden, rose from 83.4\% to 88.5\%, and the share of root-level leaves merged with a subsystem from 86.4\% to 91.4\%, both averaged in the same way (Figure~\ref{fig:boundary-errors}A, Supplementary Section~S13). The same exchange appeared for every type of connection (Figure~\ref{fig:boundary-errors}B). No Leiden setting recovered any of the 8,755 root-level leaves as a group of its own; at $0<\gamma\le 1$, no partition that is locally optimal for modularity can contain such a singleton.

\emph{The metrics disagreed about this exchange.} ARI, pair F1 and a2a rose ($+1.22$ points for a2a, $[0.75,1.69]$, small on its compressed scale). MoJoFM fell by 4.74 points ($[3.60,5.94]$) and was highest at $\gamma=1.00$. This fits its cost model (Section~\ref{sec:related-sar}): joining the pieces of a split subsystem is cheap, and separating merged subsystems is expensive.

\emph{The gain also depended on the scoring rule.} When root-level leaves were scored as well (R0), the gain of $\gamma=0.25$ over $0.50$ shrank from 0.031 to 0.008 and its interval included zero ($[-0.009,0.026]$). The gain of the selector fell from 0.032 to 0.018 ($[0.001,0.036]$). The selector therefore stayed ahead of the fixed value under R0 ($+0.010$, $[0.001,0.020]$), and also on MoJoFM under R1 ($+1.29$ points, $[0.57,2.13]$).

\subsection{Established recovery algorithms}\label{sec:acdc-limbo}
\emph{Three established algorithms agreed less with the documented subsystems than fixed $\gamma=0.25$} (Table~\ref{tab:large-policies}). Bunch-style TurboMQ broke the subsystem interiors of the larger models into 78.73 clusters on average and scored below every Leiden setting on all four metrics. Its objective adds up one term per cluster, which can reward many small, dense clusters in sparse dataflow graphs.

For ACDC and LIMBO we wrote and time-stamped a plan before the run, although all earlier scores were known by then (Supplementary Section~S15). ACDC can read a signal as a dependency in either direction, so we ran both: from receiver to driver (ACDC-uses) and from driver to receiver (ACDC-flow). LIMBO ran with its own rule for the number of clusters (LIMBO-auto) and with the number returned by $\gamma=0.25$ (LIMBO-matched). Compared with $\gamma=0.25$, ARI was lower by 0.245 ($[0.210,0.279]$) and 0.246 ($[0.217,0.275]$) for the two versions of ACDC, and by 0.250 ($[0.223,0.278]$) and 0.192 ($[0.167,0.215]$) for the two of LIMBO.

Two simple explanations do not seem to account for these gaps. LIMBO reached only 0.244 when it was given the documented number of groups, so the choice of that number alone does not explain its gap. The documentation of ACDC calls it unsuitable below 100 source files (Supplementary Section~S15.5), but on the 68 models with more than 240 leaves it still scored only 0.099 and 0.146, against 0.374 for $\gamma=0.25$. ACDC did hide fewer links between subsystems (37.5\% and 50.4\%) but split about four in five subsystems. These results concern connections alone, not the full algorithms on source code.

\section{Discussion}\label{sec:discussion}

\subsection{Answers to the research questions}\label{sec:discussion-answers}
\emph{RQ1.} Under the registered criteria, block moves did not recover documented granularity without tuning. They had higher mean ARI than raw one-move, but H1 and H2 were inconclusive, and tuned exact modularity had higher mean ARI. The scoring rule changed which of raw block moves and tuned one-move had the higher mean ($-0.004$ ARI under R0, $+0.046$ under R1); modularity stayed ahead of both under either rule. \emph{RQ2.} On average, yes: the selector improved mean R1 ARI over the small-trained resolution by $+0.032$ ($[0.011,0.053]$), although the median difference was 0. One fixed $\gamma=0.25$, chosen post hoc, recovered $+0.031$ with one Leiden run instead of nine. Per-diagram selection added nothing measurable to this in R1 ARI but stayed ahead under R0 ($+0.010$, $[0.001,0.020]$). \emph{RQ3 (exploratory).} Coarsening from $\gamma=0.50$ to $0.25$ split fewer subsystems but hid more links between subsystems. ARI, pair F1 and a2a rose with this change and MoJoFM fell, so no single metric separated the two sides of the trade-off. On larger models, Bunch-style TurboMQ, structural ACDC and LIMBO hid fewer links than $\gamma=0.25$ but split more subsystems, and all agreed less with documented interiors (Supplementary Table~S39).

\subsection{Extraction gates and learned granularity}\label{sec:discussion-gates}\label{sec:discussion-tuning}
\emph{Why Modelica could not be evaluated.} The primary study was stopped when only 12 of 201 development classes yielded connections. Continuing would have delayed SLNET by up to about 95 days, because the last freeze covered both corpora (Supplementary Section~S2.2). Later repairs to our reader raised the count to 75. Under the frozen leaf rule, however, every linked leaf in all 20 models of suitable size sat at the root, so there were no groups to recover; a broader rule left six distinct models from one unit (Supplementary Section~S10). The question for Modelica remains unanswered.

\emph{Why block moves still merged too much.} We can describe the failure but not isolate its cause. The added sets were expected to make the intercept negative, yet it stayed positive. Each split set in fact pulls the intercept upwards when the other weights are held fixed (Eq.~\eqref{eq:split}), but all weights were refitted together, which prevents a firm conclusion. The comparison with the closed rule \blockS is confounded as well, because its limit of three links kept only about 23\% of the connected splits on the exploration models.

\subsection{Implications for architecture recovery and benchmarking}\label{sec:discussion-practice}
Four recommendations follow for recovery tools and benchmarks that see only the topology. They apply to models like those studied here (Section~\ref{sec:threats-external}).

\emph{State what counts as correct.} Report both R0 and R1, say whether root-level blocks belong to the task, and tune every method on the rule that is reported.

\emph{Include modularity without tuning as a baseline.} On small models it had higher mean ARI than every learned score, without any training data. The learned weights offer a possible reason: they favour pairs that share a neighbour or a block type, so hubs at the root can pull unrelated subsystems together (in 41.8\% of the models, the leaf with the most links sat at the root). Even modularity was far from the reference: about half of all leaves would have to change group under R0, and 37\% under R1.

\emph{Compare resolution selectors with one coarse fixed resolution, and report runtime.} Subsystem counts grew far more slowly than diagram size. This is consistent with readability guidelines such as \texttt{db\_0144} \cite{maab-db0144}, although different projects at different sizes prevent a firm conclusion. On larger models, a constant $\gamma=0.25$ recovered nearly all of the selector's gain under R1. On small models the same value did worse than $\gamma=1$ (0.248 against 0.313 under R0, 0.433 against 0.480 under R1; Supplementary Table~S24), so the advice concerns larger diagrams. Our adaptations of established algorithms did less well: TurboMQ and structural ACDC split too much, and LIMBO trailed even with the documented number of groups.

\emph{Report both kinds of boundary error.} With coarser groups, ARI and a2a rose as fewer subsystems were split, whereas MoJoFM fell as more of them were merged. Benchmarks should therefore report ARI or pair F1, MoJoFM and a2a together with explicit rates of split subsystems and hidden links. Tools should also show block types and signal directions, so that modellers can inspect candidate interfaces; we have not tested whether this helps them.

\subsection{Lessons for pre-registered studies and future work}\label{sec:discussion-lessons}
Five procedural lessons apply to other empirical studies in software engineering. Validate extraction on external repositories before registering a study. Fix the wording for stopped and inconclusive outcomes in advance. Match rules about solver certificates to realistic time limits. Plan the size of non-inferiority studies from data that resemble the target. Freeze verification code separately from the code that runs the study (Section~\ref{sec:threats-deviations}). Future work could detect root-level blocks from their type and interface, let the resolution vary with diagram size on new projects, repeat the Modelica study with the repaired parser (Supplementary Section~S10), and measure review time and effort with users \cite{tan2024rearrange}.

\section{Threats to validity}\label{sec:threats}

\subsection{Construct validity}\label{sec:threats-construct}
References are authors' documented simulation hierarchies, not physical-product decompositions; 82.4\% of the 5,100 candidate files come from MATLAB Central and 17.6\% from GitHub (Supplementary Section~S4.9). Authors may group blocks for reasons that connections do not show, such as test benches or layout; the five scoring rules, the reference audit and the check on root-level leaves (Section~\ref{sec:root-control}) give some indication of how much this matters. Several parsing choices also shape the graphs: Stateflow charts, library-linked blocks and model references stay opaque, variant models are excluded, routing blocks are contracted, and unresolved tags and control ports are dropped. We do not report how many links each choice affects. The three established algorithms are adaptations: TurboMQ runs on undirected graphs rather than Bunch's directed, weighted ones, and ACDC and LIMBO lack the names and other attributes that they can use in software.

\subsection{Internal validity}\label{sec:threats-internal}
Prior OSDR exposure shaped the block-move estimator and thresholds (Section~\ref{sec:prereg-disclosure}). Held-out confirmation therefore relied on corpora that were downloaded only after F0, on excluding exposed models and on sealing the references (Supplementary Section~S1.5). That F0 preceded the download rests on private timestamps and internal logs; we cannot point to a public registration from that time. In H2 and H3 only the comparator was tuned, which deliberately favoured it. All Section~\ref{sec:posthoc} checks and, in Section~\ref{sec:size-transfer}, all analyses beyond the pre-specified comparison of the selector with $\gamma=0.50$ and $1.00$ are exploratory post hoc.

\subsection{Deviations and process notes}\label{sec:threats-deviations}
Supplementary Section~S6 lists five deviations from the protocol (DEV-1--DEV-5) and six process notes (N1--N6). Most relevant is DEV-3: the scoring and verification programs were changed after the first fit and installed 29\,s before F1. A review found no way for the changes to alter a registered number, but unlogged reads cannot be excluded. The notes record that five software installations had no independent review (N3) and that the paper was centred on Simulink and extended by the larger-model study after the verdicts were known (N6). Public posting of the Modelica gate note could not be verified. All registered verdicts are reported unchanged.

\subsection{External, conclusion and reliability validity}\label{sec:threats-external}\label{sec:threats-conclusion}\label{sec:threats-reliability}
The results come from connected public SLNET models with at least two subsystems of several leaves. Whether they hold for flat diagrams, proprietary industrial models, other modelling languages or physical products is untested. Near-duplicates that differ in structure were not detected and may occur on both sides of the split. Registered decisions used intervals over models without adjustment for multiple contrasts; intervals over units are reported next to them and were primary in the larger-model study. Seeds, tie-breaking and the solver version were fixed, but whether a decode reaches the time limit still depends on the load of the computer.

In the larger-model study, the models differ from the training models in size and also come from other projects, so the two effects cannot be separated. The prospective intervals hold for one fitted selector, one vertex order and one Leiden seed. The verification rebuilt the references from the same parser output, not from a second parser or human judgement. The analyses by connection role and block type are descriptive and do not show that a mismatch with the documentation is a design error.

\section{Conclusion}\label{sec:conclusion}
We asked whether subsystem boundaries that modellers documented can be recovered from the connections of a flattened Simulink model, and how large the recovered groups should be. In a pre-registered test, a learning rule that considers moves of whole modules was not confirmed as a solution. It improved ARI over single moves ($+0.101$) but missed the threshold for module counts, was not shown to match tuned single moves, and trailed tuned exact modularity. The planned primary corpus, Modelica, could not be evaluated, so this result stands as a replication on 249 held-out Simulink models only.

On 380 larger models, a selector trained on small models improved mean ARI by 0.032 ($[0.011,0.053]$) over the fixed resolution tuned on the same small models, although the median difference was 0. In exploratory analyses, one fixed coarser resolution recovered almost all of this gain. It split fewer subsystems but hid more of the links between them. ARI and a2a rewarded this and MoJoFM did not. With root-level blocks scored as well, much of the gain disappeared and the selector kept a small advantage. TurboMQ and structural versions of ACDC and LIMBO agreed less with the documented subsystems.

For tools, our data suggest modularity as a starting point, with a coarser resolution for larger diagrams only. For benchmarks, one agreement score is not enough: the share of split subsystems, the share of hidden links and the treatment of root-level blocks should be reported next to it. Whether better agreement saves modellers any review effort remains to be tested.

\section*{CRediT authorship contribution statement}
\textbf{Jinho Jeong:} Methodology, Software, Formal analysis, Validation, Writing -- original draft. \textbf{Young-Jin Yoo:} Conceptualization (industrial problem formulation and modular product architecture requirements), Project administration, Writing -- review \& editing. \textbf{Jin-Hoi Kim:} Conceptualization (modular-design domain expertise and DSM-based architecture interpretation), Validation (interpretation of findings from a modular-design perspective), Writing -- review \& editing. \textbf{Jongeun Choi:} Supervision, Methodology, Writing -- review \& editing.

\section*{Funding}
The work of Jongeun Choi was supported by the Institute of Information \& Communications Technology Planning \& Evaluation (IITP) grant funded by the Korea government (MSIT) (RS-2026-25524880). The preceding industrial study was supported by the Technology Innovation Development Program funded by the Ministry of SMEs and Startups (MSS), Korea, and managed by TIPA (Grant No.~S3142878, ``Development of an Inverse-Reinforcement-Learning-Based Modular Product Design Application for Smart Manufacturing''); the present public-model study received no direct support from that grant. The funders had no role in the study design; the collection, analysis or interpretation of data; the writing of the article; or the decision to submit it.

\section*{Declaration of competing interests}
Y.-J. Yoo and J.-H. Kim are executives of P\&P Advisory Co., Ltd. Y.-J. Yoo is an equity holder and also serves on its board of directors. The company provides modular design and product lifecycle management consulting and related software services, and may commercialise offerings in modular product architecture. The present study used publicly available models.

\section*{Data and code availability}
All empirical models originate from public third-party archives: SLNET~v2.0 \cite{slnet-zenodo} (Zenodo, \href{https://doi.org/10.5281/zenodo.5259648}{\nolinkurl{10.5281/zenodo.5259648}}) and six BSD-3-Clause Modelica library releases (Supplementary Table~S1). Third-party source files are not redistributed; attributions and release digests are listed in \texttt{SOURCE\_ATTRIBUTIONS.md}. This study and its archive neither use nor contain proprietary DSMs, expert labels or confidential partner data from the preceding industrial study.

The replication and verification package \cite{gran-package} is publicly deposited in Zenodo (\href{https://doi.org/10.5281/zenodo.25555380}{\nolinkurl{10.5281/zenodo.25555380}}, which resolves to the latest version). It contains the protocol, RFC~3161 tokens, anonymised unit sums, the registered SLNET code, the ACDC and LIMBO plan and code, and offline verification scripts for the registered, prospective, boundary-error, MoJoFM/a2a and ACDC/LIMBO analyses. The package does not list model identifiers, split assignments or per-project licence classes, which the frozen protocol had planned to release (Supplementary Section~S6); the split follows a deterministic rule stated in the protocol and implemented in the released code. Registered contrasts and unit-clustered intervals can be recomputed offline from the anonymised aggregates. Replaying individual decodes requires the upstream archives and the pinned environments (Supplementary Sections~S9--S11, S14 and~S15).

\section*{Supplementary material}
The supplementary document (Sections~S1--S15, Tables~S1--S42) gives corpus rules, the statistical protocol, fits, theory, deviations and additional results.

\section*{Declaration of generative AI and AI-assisted technologies in the manuscript preparation process}
During the preparation of this work, the authors used generative AI and AI-assisted coding tools (OpenAI Codex, Anthropic Claude Code and Google Antigravity) to assist with manuscript drafting and language editing, analysis and verification code checks, and plotting scripts. After using these tools, the authors reviewed and edited the content and code as needed and take full responsibility for the content of the published article.

\section*{Acknowledgements}
We thank the contributors to SLNET and the maintainers of the six Modelica libraries in Supplementary Table~S1 for making their models available for research.

\setlength{\bibsep}{2pt plus 0.8pt minus 0.5pt}
\bibliographystyle{elsarticle-num}
\bibliography{refs}
\end{document}